\documentclass[conference]{IEEEtran}
\IEEEoverridecommandlockouts

\usepackage{cite}
\usepackage{amsmath,amssymb,amsfonts}
\usepackage{graphicx}
\graphicspath{{Figures/}}
\usepackage{textcomp}
\usepackage{xcolor}
\usepackage{array}
\usepackage{booktabs}
\usepackage{tabularx}
\usepackage{url}
\usepackage{algorithm}
\usepackage{enumitem}
\usepackage{multirow} 
\usepackage{booktabs}
\usepackage{multirow}
\usepackage{threeparttable}
\usepackage{tikz}
\usepackage{makecell}
\def\BibTeX{{\rm B\kern-.05em{\sc i\kern-.025em b}\kern-.08em
    T\kern-.1667em\lower.7ex\hbox{E}\kern-.125emX}}

\newcommand{\circled}[2][blue]{%
  \tikz[baseline=(c.base)]\node[circle, fill=#1, text=white,
    inner sep=0pt, minimum size=1.2em, font=\footnotesize\bfseries] (c) {#2};%
}

\begin{document}
\title{relSpatz: A Low-Cost End-to-End Fault-Tolerant RISC-V Vector Cluster for AI in Space}

\author{
\IEEEauthorblockN{%
  Maoyuan~Cai\IEEEauthorrefmark{1},
  Amirhossein~Kiamarzi\IEEEauthorrefmark{1},
  Danilo~Cammarata\IEEEauthorrefmark{2},
  Luca~Benini\IEEEauthorrefmark{1}\IEEEauthorrefmark{2},\\
  Davide~Rossi\IEEEauthorrefmark{1},
  Angelo~Garofalo\IEEEauthorrefmark{1}
}
\IEEEauthorblockA{%
  \IEEEauthorrefmark{1}\textit{DEI, University of Bologna}, Bologna, Italy \quad
  \IEEEauthorrefmark{2}\textit{IIS, ETH~Z\"{u}rich}, Z\"{u}rich, Switzerland\\
  \{maoyuan.cai, amirhossein.kiamarz2, luca.benini, davide.rossi, angelo.garofalo\}@unibo.it,
  dcammarata@iis.ee.ethz.ch
}
% \IEEEauthorblockA{%
%   \IEEEauthorrefmark{1}\textit{DEI, University of Bologna},
%   Bologna, Italy,\\
%   \{maoyuan.cai, amirhossein.kiamarz2, luca.benini,
%   davide.rossi, angelo.garofalo\}@unibo.it
% }
% \IEEEauthorblockA{%
%   \IEEEauthorrefmark{2}\textit{IIS, ETH~Z\"{u}rich},
%   Z\"{u}rich, Switzerland,\\
%   dcammarata@iis.ee.ethz.ch
% }
}
\maketitle

% ─────────────────────────────────────────────────────────────────────────────
\begin{abstract}
Vector processors with reduced-precision floating-point support are a promising architectural paradigm to accelerate modern AI workloads on board autonomous space systems, due to their favorable balance between programmability, performance, and energy efficiency. However, radiation-induced single-event effects (SEEs) challenge reliable AI execution on such processors. Applying conventional component-wise or coarse-grained fault-tolerance techniques based on Error Correcting Code (ECC) and Dual/Triple Modular Redundancy (DMR/TMR) incur substantial area and power overhead. We present relSpatz, a low-cost end-to-end fault-tolerant RISC-V vector cluster based on three techniques. First, we introduce end-to-end protection of the vector memory-access path, combining ECC-protected payload and transaction fields, without per-component re-encoding or re-voting, and applying TMR only to handshakes. Second, we introduce a reduced-precision FPU shadow checker that computes and checks floating-point operations at lower precision, while retaining the original dynamic range. This reduces FPU-protection area overhead by 64\% compared with bit-exact full DMR, while tolerating small numerical deviations absorbed by AI algorithms. Third, we protect the low-footprint scalar core with TMR and the instruction-cache hierarchy with parity. relSpatz reduces dangerous fault outcomes by 99.9\% over the unprotected Spatz baseline, introducing only 33.3\% area overhead with a maximum-frequency degradation of only 8\% and less than 10\% throughput degradation on fault-free MatMul execution. Compared to a conventional component-wise protection design with full FPU duplication, ECC protection on memory elements, and TMR on control blocks, relSpatz reduces area by 16.1\% and reduces power consumption on dense AI kernels by up to 31.5\%.
\end{abstract}


% ─────────────────────────────────────────────────────────────────────────────
\section{Introduction}
On-board AI is increasingly important for autonomous space systems, where sensor data must often be processed locally under stringent latency, bandwidth, and energy constraints\cite{rebelo2025applications}. Reduced-precision floating-point formats such as FP16, FP8, and BF16 are widely used in modern AI workloads to improve computational and energy efficiency while retaining sufficient numerical accuracy\cite{wang2018training,burgess2019bfloat16}. Vector processors supporting these formats exploit data-level parallelism while balancing programmability, performance, and energy efficiency, making them effective for space AI.
\newline Space computing systems must also operate reliably under ionizing
radiation, where single-event effects (SEEs) can corrupt architectural
state, computation results, or control flow \cite{dodd2003basic}. Fault tolerance is particularly costly in vector architectures because of their large vector register files (VRFs), parallel floating-point units (FPUs), wide memory interfaces, and distributed control logic. Coarse-grained duplication incurs substantial
hardware overhead \cite{barbirotta2023fault},
while component-wise protection can introduce redundant protection and
leave vulnerable boundaries between protection domains
\cite{rogenmoser2026checks}.
Floating-point computation for AI provides an opportunity to reduce this cost. Fault-sensitivity studies indicate that errors on exponent and higher-order significand bits generally have a substantially larger numerical impact than perturbations in lower-order significand bits \cite{mubarik2026bit,cai2026not}. This motivates reduced-precision checking that preserves the exponent range while reducing significand precision, thereby lowering FPU protection area for numerically tolerable deviations. 

%Existing fault-tolerant approaches targeting vector machines range from application-specific software detection based on ABFT, rely on component-level hardware protection, or focus on the protection of the HOST processor only.
%
%However, these solutions incur substantial replication or performance cost, protect only selected vector components, or leave the vector processors exposed to SEEs.
%

% More general approaches propose end-to-end protection of MCU-class systems, but do not explore vector processors.

% Existing fault-tolerant approaches for vector machines range from application-specific software detection
% \cite{abed2026algorithm} to component-level hardware protection
% \cite{barbirotta2023fault,barbirotta2024enhancing}. More general solutions envision end-to-end SoC protection
% \cite{rogenmoser2026checks}. However, they either incur substantial
% replication or performance cost, protect only selected vector components,
% or target scalar and MCU-class systems. 

\begin{table*}[t]

\centering

\caption{Comparison of fault-tolerant vector-processing solutions.}

\label{tab:vector_ft_comparison}

\scriptsize

\setlength{\tabcolsep}{3pt}

\renewcommand{\arraystretch}{1.15}

\resizebox{\textwidth}{!}{%
\begin{tabular}{p{2.3cm} p{3.0cm} p{3.0cm} p{3.0cm} p{3.0cm} p{3.0cm}}

\hline

\textbf{Metric} &
\textbf{\cite{abed2026algorithm}\textsuperscript{a}} &
\textbf{\cite{barbirotta2023fault} (A)\textsuperscript{b}} &
\textbf{\cite{barbirotta2023fault} (B)\textsuperscript{b}} &
\textbf{\cite{barbirotta2024enhancing}\textsuperscript{c}} &
\textbf{relSpatz\textsuperscript{d}} \\

\hline

\textbf{Fault-tolerant design} &
Software ABFT &
Buffered TMR;\newline
replicated VCU;\newline
temporal redundancy &
Buffered TMR;\newline
shared VFUs;\newline
private SPMs &
Temporal duplication;\newline
VRF ECC;\newline
rollback/scrubbing &
E2E ECC + TMR;\newline
reduced-precision FPU checking;\newline
selective scalar/I\$ redundancy \\

\hline

\textbf{Fault model / FI tool} &
SAF;\newline
Cadence Xcelium Fault Simulator &
SEU;\newline
custom FI on UVM &
SEU;\newline
UVM fault simulation &
SEU;\newline
UVM fault simulation &
SEU;\newline
Synopsys VC Z01X \\

\hline

\textbf{Data formats} &
FP64 &
INT8, INT16, INT32 &
INT8, INT16, INT32 &
INT8, INT16, INT32, INT64; FP64 &
FP8, FP16, BF16, FP32 \\

\hline

\textbf{Area overhead} \textsuperscript{e} &
0 &
LUT: 22.5\%; FF: 56.7\% \newline
BRAM: 33.3\%; DSP: 87.3\% \textsuperscript{f} &
LUT: 17.3 \%; FF: 11.6\% \newline
BRAM: 33.3\%; DSP: 29.1\% \textsuperscript{f} &
7.5\% &
33.3\% \\

\hline

\textbf{Frequency overhead} \textsuperscript{e} &
0 &
14.4\% &
16.3\% &
2.6\% &
8.0\% \\

\hline

\textbf{Power overhead} \textsuperscript{e} &
N/R &
N/R &
N/R &
N/R &
51.4\%\\

\hline

\textbf{Performance overhead} &
21\%--95.19\% &
3.1\%--5.2\% &
58.6\% &
100\% &
$<10\%$ (MatMul) \\

\hline

\textbf{Residual failure rate} &
no FS protection \newline
5.03\% FD\textsuperscript{h} &
3.7\% FS\textsuperscript{g} \newline
FD not reported &
22\% FS\textsuperscript{g} \newline
FD not reported&
12.4\% FS\textsuperscript{g} \newline
FD not reported &
0.01\% FS\textsuperscript{g};\newline
0\% dangerous FD\textsuperscript{h} \\

\hline

\end{tabular}%
}

\vspace{1mm}

\parbox{\textwidth}{%
\scriptsize
\textsuperscript{a} Spatz RTL;
\textsuperscript{b} FPGA implementation;
\textsuperscript{c} GF22FDX post-synthesis;
\textsuperscript{d} GF12LPP post-layout;
\textsuperscript{e} overheads with respect to a baseline non-protected implementation of the design;
\textsuperscript{f} reported overheads on all FPGA resources;
other resource changes are 11.6\% FF overhead, 33.3\% BRAM overhead,
and 29.1\% DSP reduction;
\textsuperscript{g} FS: system failure;
\textsuperscript{h} FD: faulty data (data corruption)
}

\end{table*}

Existing fault-tolerant approaches for vector machines range from application-specific
software detection~\cite{abed2026algorithm} to component-level hardware
protection~\cite{barbirotta2023fault,barbirotta2024enhancing}, but incur
substantial replication or performance cost, or protect only selected
components. End-to-end SoC protection
instead targets scalar and MCU-class systems~\cite{rogenmoser2026checks}.
Efficient end-to-end
protection of vector storage, computation, and memory-access paths while
exploiting the numerical tolerance of AI workloads remains underexplored. 
To address this gap, we present relSpatz, a low-cost end-to-end fault-tolerant RISC-V vector cluster for space AI. relSpatz combines end-to-end protection of the vector memory-access path, reduced-precision FPU shadow checking, and selective redundancy of reliability-critical control and instruction-fetch structures, with detected uncorrectable faults handled by interrupt-driven software recovery.
\newline The main contributions of this paper are:
 \begin{itemize}
%\begin{enumerate}[nosep, topsep=0pt, leftmargin=*, label=\arabic*)]
\item End-to-end protection of the vector memory-access path, combining
ECC-protected payload and transaction fields with end-to-end TMR
handshakes, with no dangerous outcomes observed in the
VRF-to-memory interconnect campaigns, without full interconnect
triplication;
  \item Reduced-precision FPU shadow checking exploiting AI numerical tolerance, reducing FPU-protection area overhead by 64\% versus full FPU DMR while tolerating small deviations compared to fault-free results;
  %\item Selective redundancy of scalar-control and instruction-fetch structures, suppressing system crashes to near zero;
 \item Post-layout evaluation in GlobalFoundries 12LPP technology showing 16.1\% lower area and up to 31.5\% lower workload power consumption than component-wise protection, while
improving energy efficiency by up to 44.4\%, with up to 1.2\% lower throughput when computing dense AI workloads.
 \item Comprehensive fault-injection evaluation across the entire relSpatz cluster, interconnect, and FPU targets, achieving a 99.9\% reduction in dangerous outcomes over baseline.
 
 \end{itemize}
%\end{enumerate}
%Compared with prior work, relSpatz extends protection to the entire vector cluster in a post-layout implementation supporting FP8, FP16, BF16, and FP32.
To the best of our knowledge, relSpatz is the first work to integrate end-to-end protection and reduced-precision FPU checking into a vector processor for AI, easing the trade-off between reliability and area/performance overhead of state-of-the-art solutions. For experiment replication and to foster further research, the RTL of relSpatz is released open-source~\footnote{https://github.com/pulp-platform/spatz/tree/relSpatz}.

% To the best of our knowledge, relSpatz is the first contribution that explores end-to-end protection to a vector cluster, and evaluates the benefits and costs of reduced-precision checkers applied to a vector processor to reduce the performace-area vs reliability trade-off typical of state-of-the-art solutions.
% ─────────────────────────────────────────────────────────────────────────────

\section{Related Work}
\label{sec:related}

Reliability studies on vector processors reveal a trade-off between performance and fault vulnerability. Although vectorization can shorten task execution time and reduce the vulnerability window \cite{imianosky2023implementation}, the increased architectural state and wider VRFs enlarge the exposed fault surface~\cite{abich2025assessing}. Radiation experiments show that an unprotected vector extension can remain a significant source of computation errors even when the surrounding SoC and the host processor are fault-tolerant~\cite{imianosky2026reliability}.

Tab.~\ref{tab:vector_ft_comparison} summarizes representative fault-tolerant vector-processing solutions. Software ABFT~\cite{abed2026algorithm} is effective at detecting stuck-at faults and can also be applied to transient upsets. While it incurs no area or power overhead, it suffers a high performance penalty of 21\%–95\%, and it does not detect fault-errors that lead to system failures. 
Barbirotta et al.\cite{barbirotta2023fault} implement buffered TMR with a fully replicated vector coprocessing unit on the Klessydra-T13 integer vector processor on FPGA, showing a low failure rate (3.7\%) and limited performance overhead (5.2\%), but at high area cost. On the other hand, a second configuration of Klessydra-T13 shares the vector functional units among the hardware threads of the host, reducing area cost but incurring significant performance overhead (58.6\%) and a higher system failure rate than the first configuration. A separate study~\cite{barbirotta2024enhancing}, instead, apply temporal redundancy on Vitruvius, an integer vector processor with FP64 capabilities, through vector-instruction duplication to minimize area overhead, but show a performance overhead surpassing 100\%. 
Overall, all these solutions heavily trade-off performance against fault-tolerance. Related space-oriented designs such as SPARROW~\cite{bonet2022sparrow} and HARV-SoC~\cite{imianosky2026reliability} integrate SIMD/vector acceleration into space-qualified or fault-tolerant processors, but leave the accelerator itself without dedicated fault protection. None of the existing fault-tolerant vector solutions targets vector processors with reduced-precision floating-point capabilities, nor a broader end-to-end protection of the vector processor, from computation to memory.

Other studies show that vulnerability is non-uniform across vector structures~\cite{cai2026not}, and that floating-point bits carry unequal numerical significance, with sign and exponent corruptions dominating application-level failures while deviations confined to low-order significand bits are frequently absorbed~\cite{coelho2025impact}. Reduced-precision checking exploits this asymmetry to detect large numerical corruptions while tolerating small ones: Zhang et al.~\cite{zhang2015reduced} implement a dedicated hardware reduced precision checker for a scalar FP32 FPU, while dos Santos et al.~\cite{dos2021reduced} realize reduced-precision duplication in software on mixed-precision GPUs.
This asymmetry is particularly useful in transprecision vector FPUs, where reduced-precision checking can be extended across multiple floating-point formats to reduce the hardware cost of protection through hardware reuse.

%Fault-sensitivity studies additionally show non-uniform vulnerability across vector structures \cite{cai2026not} and unequal numerical significance across floating-point bits. Reduced-precision checking can detect large numerical corruptions while tolerating deviations confined to low-order significand bits \cite{zhang2015reduced,dos2021reduced}, and small computational perturbations can be masked at the DNN level \cite{coelho2025impact}. 
Unlike prior work, relSpatz reduces the trade-off between performance and fault-tolerance and extends the protection to the entire vector cluster. 

\section{Architecture}
\label{sec:Architecture}
\begin{figure}[t]
    \centering
    \includegraphics[
        width=\columnwidth,
        % trim={0 20cm 0 0},
        clip
    ]{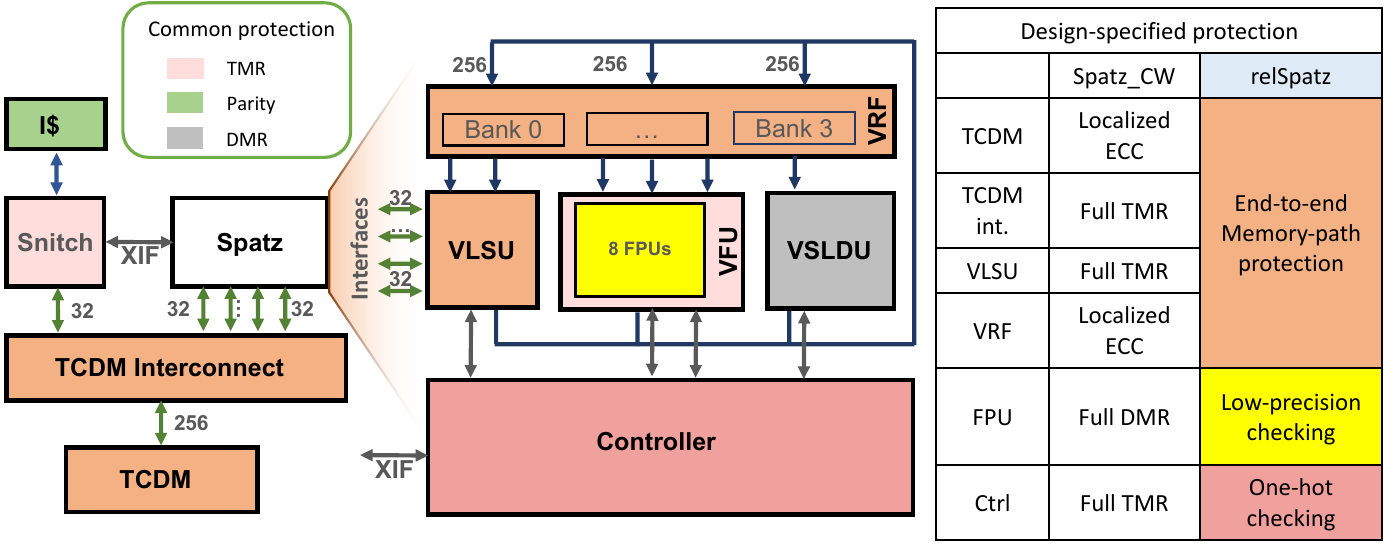}
    \caption{Spatz architecture and protection strategies of Spatz\_CW and relSpatz.}
    \label{fig:overview}
\end{figure}

% moved background here
relSpatz builds on the Spatz RISC-V vector cluster\cite{perotti2025spatz}, consisting of a Snitch scalar core, a vector processing subsystem with a vector register file (VRF), a vector functional unit (VFU), a vector load/store unit (VLSU), and a vector slide unit (VSLDU), connected to a multi-bank TCDM through a low-latency interconnect. The baseline supports FP8, FP16, BF16, and FP32 execution through the FPnew-based floating-point units (FPUs). relSpatz retains the baseline datapath and ISA support while adding protection mechanisms to the vector memory path, FPU execution, scalar control, and instruction-fetch structures.
Fig.~\ref{fig:overview} shows the baseline Spatz architecture and summarizes the protection strategies adopted by Spatz\_CW and relSpatz. We avoid comparing against a coarse-grained DMR of the cluster; we argue its $>2\times$-by-design area overhead is not a viable solution for AI processors. 

Spatz\_CW adopts a conventional component-wise protection strategy, which we implement as a reference fault-tolerant design to quantify the benefits of the proposed approach. Protection in relSpatz covers three domains, detailed in the following subsections: vector memory-access path, floating-point execution, and scalar control and instruction fetch.

Error indications from all protection mechanisms are aggregated by a centralized fault monitor, which raises a machine-level interrupt on uncorrectable events to invoke a user-defined software recovery routine. In this work, recovery restarts the considered compute kernel (e.g., MatMul of an AI layer). Although finer-grained software checkpoints can lead to faster recovery, this analysis is beyond the scope of the paper.

\subsection{End-to-End ECC-protected vector memory-access path}

\begin{figure}[t]
\centering
\includegraphics[width=\columnwidth]{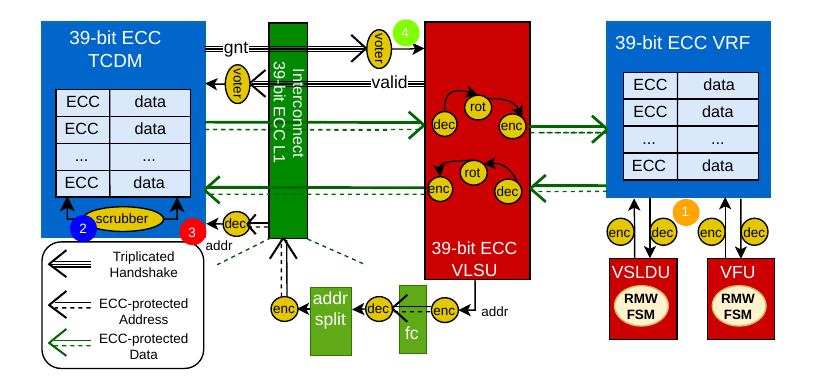}
\caption{End-to-End Protection Across the VRF--VLSU--TCDM Memory-Access Path}
\label{fig:datapath}
\end{figure}

Conventional ECC protection is typically confined to storage structures, leaving data and transaction information exposed to faults while in transit between memory and the other architectural components. relSpatz instead adopts a heterogeneous, end-to-end protection strategy, shown in Fig.~\ref{fig:datapath}. Data produced by the VFUs is ECC-encoded~\circled[orange]{1} with SECDED Hsiao codes over 32-b words and stored in the VRF. Vector payloads remain ECC-protected throughout storage, VLSU, interconnect, and memory, and are decoded only where the protected information must be interpreted or modified, i.e., in the VFUs. Since ECC is computed over 32-b data words, sub-word stores require a read--modify--write (RMW) sequence, in which the codeword is first decoded, merged with the updated bytes, and re-encoded before write-back. The resulting extra latency has a negligible impact on overall performance, as it is amortized over vectorized memory accesses, as discussed in Section~\ref{sec:results-PPA}. The TCDM integrates scrubbers that automatically correct single-bit errors at a configurable period~\circled[blue]{2}. The VRF, in contrast, does not include scrubbing, since it is updated frequently during computation and data residing there exhibits much lower temporal locality than TCDM.

Address and memory-control fields in the VLSU and interconnect are ECC-protected across successive transport stages, with protection renewed at the functional boundaries where their values must be processed for routing and arbitration~\circled[red]{3}. In addition, handshake signals are triplicated (TMR) at the endpoints of the vector memory path (VLSU and TCDM)~\circled[green]{4} and propagated as independent replicas through the interconnect, with majority voting applied only at the receiving endpoint, thus forming a continuous end-to-end TMR domain.

Compared with storage-only ECC, this heterogeneous protection extends fault coverage to in-flight data and transaction semantics. It also limits the number of wide ECC encoders and decoders to the points where the information must actually be modified. Compared with full interconnect TMR, it avoids component-wise replication, thereby reducing hardware cost. Detected uncorrectable ECC errors and TMR disagreements are reported to the centralized fault monitor for recovery.

\subsection{Reduced-Precision Shadow FPU Checker}
\begin{figure}[t]
\centering
\includegraphics[width=0.95\columnwidth]{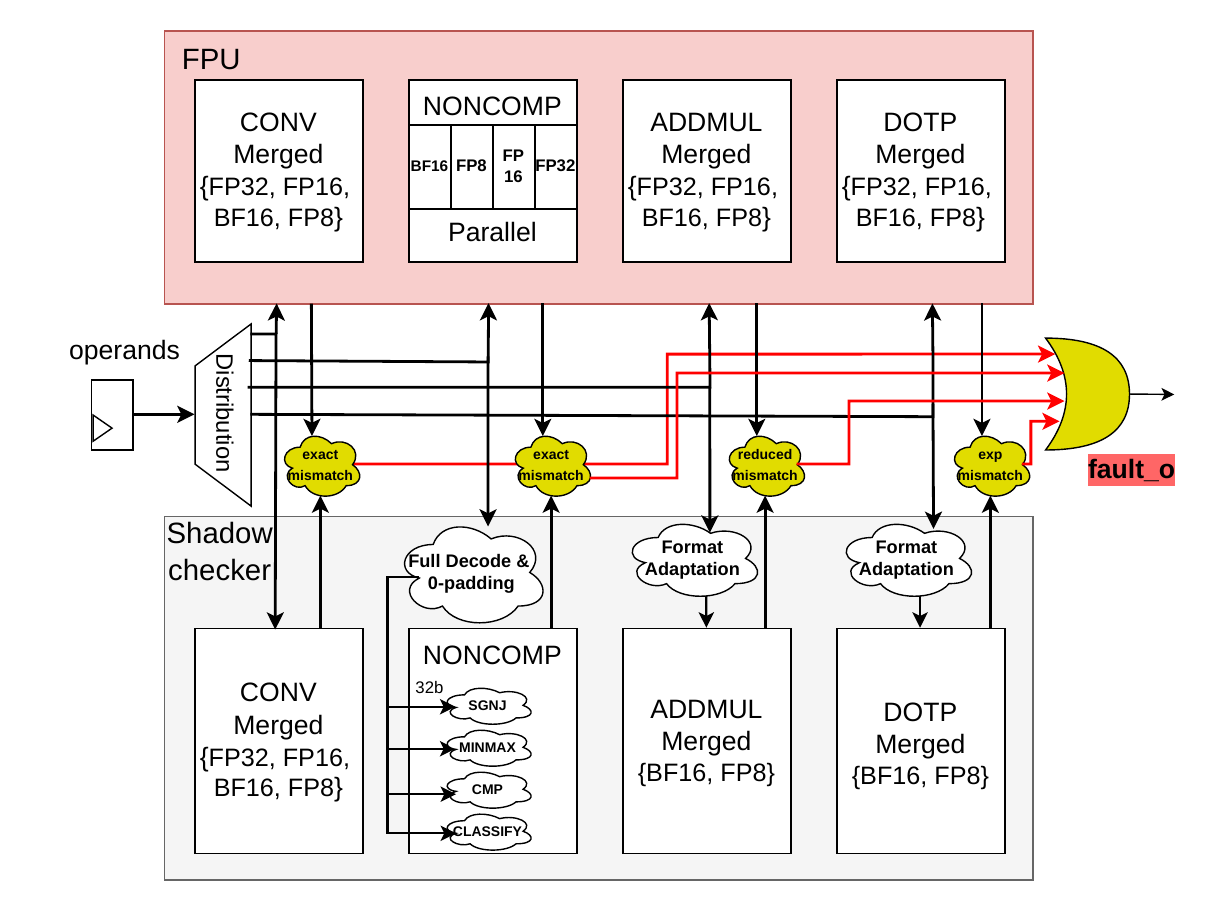}
\caption{Main FPU and Reduced-Precision Shadow FPU Checker.}
\label{fig:shadow_checker}
\end{figure}

\begin{figure*}[t]
\centering
\includegraphics[width=0.8\textwidth]{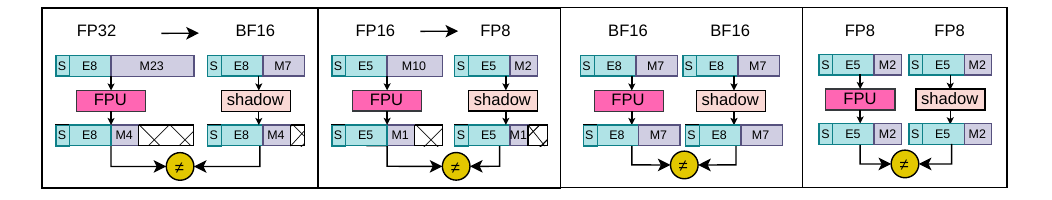}
\caption{Format-dependent FPU--shadow mapping and comparison strategy.}
\label{fig:shadow_precision}
\end{figure*}

Each FPU in relSpatz is paired with a parallel shadow checker receiving the same operands, operation, and handshake information. Built on parameterized FPnew\footnote{\url{https://github.com/openhwgroup/cvfpu}} units, the checker applies format- and operation-dependent precision and comparison criteria to reduce protection cost. The architecture and precision mapping are shown in Figs.~\ref{fig:shadow_checker} and~\ref{fig:shadow_precision}.

For addition, multiplication, and fused multiply-add/subtract (ADDMUL), FP32 (E8M23) operations are shadowed by BF16 (E8M7), while FP16 (E5M10) operations are shadowed by FP8 (E5M2), preserving exponent range while reducing significand precision. The same units are reused without precision reduction for native BF16 and FP8 execution, which are checked with bit-exact comparison. To tolerate benign quantization error in FP32 and FP16 operations, the main-FPU result is mapped to the shadow format and compared using bounded distances of four BF16 ULPs and two FP8 ULPs. These tolerances retain only high-significance fraction information and are represented in Fig.~\ref{fig:shadow_precision} as 4-bit and 1-bit mantissa checks, respectively. This exploits the limited impact of low-significance floating-point perturbations on AI inference accuracy~\cite{mubarik2026bit,coelho2025impact}.

Under cancellation-risk conditions or with subnormal inputs, the shadow result may deviate substantially even in fault-free scenarios, potentially leading to false positives. The direct comparison is therefore replaced by an input-derived exponent bound $\hat{e}$. For an FMA $a\times b+c$, $\hat{e}=\max(e_a+e_b,e_c)+2$, where the exponents are unbiased; the two-bin margin covers product normalization and accumulation growth. For finite results, this bounds the absolute deviation of any tolerated faulty output from the correct result by $2^{\hat{e}+2}$, while larger deviations trigger recovery. This range check therefore retains coverage against large-magnitude corruptions while avoiding false positives in numerically sensitive cases.

% For FP16 SDOTP, $\mathrm{FP16}\times\mathrm{FP16}+\mathrm{FP32}$ is shadowed by $\mathrm{FP8}\times\mathrm{FP8}+\mathrm{BF16}$. Since both multiplication and accumulation are performed at reduced precision, the shadow result can exhibit larger inherent deviations than ADDMUL. Ordinary cases therefore use an exponent-only comparison with one-bin slack. Cancellation-risk or subnormal-input cases instead use $\hat{e}=\max(e_{a_0}+e_{b_0},e_{a_1}+e_{b_1},e_c)+3$, accounting for product normalization and three-term accumulation. The same shadow unit is reused without input quantization for native FP8 SDOTP, where computation and comparison are both bit-exact.
For FP16 SDOTP, $\mathrm{FP16}\times\mathrm{FP16}+\mathrm{FP32}$ is shadowed by $\mathrm{FP8}\times\mathrm{FP8}+\mathrm{BF16}$. Ordinary cases use the same bounded-ULP comparison as ADDMUL. Cancellation-risk or subnormal-input cases instead use $\hat{e}=\max(e_{a_0}+e_{b_0},e_{a_1}+e_{b_1},e_c)+3$, providing additional tolerance for product normalization and three-term accumulation. The same shadow unit is reused without input quantization for native FP8 SDOTP, where computation and comparison are both bit-exact.

Non-computational operations (NONCOMP), including sign injection, min/max, comparison, and classification, use a shared full-precision functional replica with bit-exact comparison, while format conversions (CONV) use an exact duplicate FPnew conversion unit. Instruction tags and handshake consistency are additionally checked to detect real--shadow pipeline misalignment and dropped or spurious operations.

\subsection{Scalar-Core and Instruction-Cache Protection}
Faults in the scalar core or instruction-fetch path can corrupt control flow or prevent forward progress, leading to system-level failures. The Snitch scalar core is therefore protected by TMR, and the outputs of the three replicas are majority-voted. The instruction-cache is protected with a combination of parity and lightweight redundancy: parity is maintained for both data and tags; a parity error suppresses the corresponding response and forces the cache line to be refilled from the main memory. Control states such as FIFO pointers, are protected by TMR voting.

\section{Experimental Results}
\label{sec:results}
% To assess both the fault-tolerance benefits and the implementation cost of relSpatz, we evaluate three Spatz-cluster configurations: the unprotected baseline (\textit{Spatz\_BL}), a conventional component-wise protected design (\textit{Spatz\_CW}) that we implement as a reference fault-tolerant design, and the proposed end-to-end design (\textit{relSpatz}). Spatz\_CW applies independent ECC to the VRF and TCDM, exact FPU duplication, component-wise TMR on interconnect, scalar, control logic, VLSU, and the parity-bit approach on I\$.

In this section, we evaluate the fault-tolerance benefits and implementation costs of relSpatz, and we compare them against the unprotected baseline (Spatz\_BL) and a conventional component-wise protected design (Spatz\_CW).

\subsection{Power, Performance, and Area Costs}
\label{sec:results-PPA}
We synthesize and place-and-route all configurations using Synopsys
Fusion Compiler 2024.09 in GlobalFoundries 12LPP at SS, 0.72V, 125C corners, under
identical physical-design constraints. Tab.~\ref{tab:post-layout}
reports area and maximum frequency.

\begin{table}[t]
\centering
\caption{Post-layout implementation results for the evaluated Spatz configurations, in SS corner, at 0.72V, 125C.}
\label{tab:post-layout}
\footnotesize
\setlength{\tabcolsep}{4pt}
\begin{tabular}{lccc}
\toprule
\textbf{Design} &
\textbf{Area [$\mathrm{mm}^2$]} &
\textbf{Normalized Area} &
\textbf{F$_{\mathrm{max}}$ [MHz]} \\
\midrule
Spatz\_BL & 0.39 & $1.0\times$ & 952 \\
Spatz\_CW & 0.62 & $1.6\times$ & 886 \\
relSpatz  & 0.52 & $1.3\times$ & 876 \\
\bottomrule
\end{tabular}
\end{table}

relSpatz incurs only 33.3\% area overhead over Spatz\_BL while reducing 
the area of Spatz\_CW by 16.1\%. The eight FPUs account for 39\% of the total area of Spatz\_BL. 
At the FPU level, reduced-precision
checking decreases the protection area from
8378$\mu\mathrm{m}^2$ to 3029$\mu\mathrm{m}^2$ compared to a full DMR of the Spatz\_CW, a 64\% reduction.
Its maximum frequency is 8.0\% below Spatz\_BL, due to the additional voting and protection logic in the triplicated Snitch core and instruction-cache path, and within 1.1\% of Spatz\_CW.

% Runtime and power results are reported in Tab.~\ref{tab:perf-power}. Throughput combines measured execution cycles with the post-layout maximum frequency, while power is
% measured from post-layout simulations with workload-driven annotated switching activity at the 0.8V operating voltage, in TT corner. 
Runtime and power results are reported in Tab.~\ref{tab:perf-power}. Throughput combines measured execution cycles with each design's post-layout maximum frequency, while power is measured at the max frequency using workload-driven annotated switching activity at 0.8\,V in the TT corner.
% Compared with Spatz\_BL, relSpatz incurs only up to 12.6\% lower throughput and 51.4\% higher power due to the additional protection logic and memory-access operations. At the same time, relSpatz reduces by up to 40\% the power consumption with respect to Spatz\_CW, thanks to the reduced-precision shadow checker adopted.
Compared with Spatz\_BL, relSpatz incurs only up to 12.6\% lower throughput and 51.4\% higher power due to the added protection logic. On AI MatMul workloads, relSpatz reduces power consumption by up to 31.5\% compared to Spatz\_CW, thanks to the reduced-precision FPU checker and the end-to-end protection scheme.

\begin{table}[t]
\centering
\caption{Performance, power, and efficiency results for representative workloads. Overheads w.r.t. Spatz\_BL reported in [\%].}
\label{tab:perf-power}
\footnotesize
\setlength{\tabcolsep}{2.2pt}
\begin{tabular}{llrrr}
\toprule
\textbf{Workload} &
\textbf{Design} &
\textbf{GFLOP/s} &
\textbf{Power [mW]} &
\textbf{GFLOP/s/W} \\
\midrule

\multirow{3}{*}{\makecell{MatMul \\ FP8}}
& Spatz\_BL & 62.6 & 109 & 574.3 \\
& Spatz\_CW & 58.8 (-6\%) & 220 (102\%) & 267.3 \\
& relSpatz  & 58.2 (-7\%) & 165 (51.4\%) & 352.7 \\
\midrule

\multirow{3}{*}{\makecell{MatMul \\ FP16}}
& Spatz\_BL & 28.4 & 126 & 225.4 \\
& Spatz\_CW & 26.0 (-8\%) & 276 (119\%)& 94.2 \\
& relSpatz  & 25.7 (-9\%) & 189 (50.0\%) & 136.0 \\
\midrule

\multirow{3}{*}{\makecell{FFT \\ FP32}}
& Spatz\_BL & 10.3 & 113 & 91.2 \\
& Spatz\_CW & 9.4 (-9\%) & 231 (104\%)& 40.7 \\
& relSpatz  & 9.0 (-12\%) & 145 (28.3\%) & 62.1 \\
\bottomrule
\end{tabular}
\end{table}

\subsection{Fault-Injection Methodology}
\label{subsec:fault_injection}

% Fault-tolerance is evaluated with the Synopsys VC Z01X commercial RTL fault simulator. Given a design or a target sub-block (DUT), ZO1X defines the fault universe as all possible injection sites within the DUT and all possible time points throughout the testbench simulation. Therefore, protection logic added by each design remains part of its corresponding fault universe. Campaigns are executed on the following workloads, unless otherwise specified: FP32, FP16, BF16, and FP8 MatMul, FP16 SDOTP, FP32 GEMV, representative of AI computation, and FP32 FFT which has different compute, instruction, data-movement patterns. For each full-cluster campaign, more than 1.66 million randomly sampled
% single-cycle bit-flip faults are injected into flip-flops and SRAM cells
% to emulate SEU-like transient corruptions, yielding a worst-case
% statistical error bound of $\pm0.1$ percentage points at 99\% confidence.

Fault tolerance is evaluated with the Synopsys VC Z01X commercial RTL fault simulator. We focus on radiation-induced single-event upsets (SEUs), modeled at RTL as transient bit corruptions in flip-flops and SRAM cells~\cite{dodd2003basic}. For each DUT, Z01X defines the fault universe as all possible injection sites and all possible time points throughout the testbench simulation. Therefore, protection logic added by each design extends the corresponding fault universe. Campaigns are executed on the following workloads, unless otherwise specified: FP32, FP16, BF16, and FP8 MatMul, FP16 SDOTP, FP32 GEMV, representative of AI computation, and FP32 FFT, which has different compute, instruction, and data-movement patterns. 
Each campaign is built to yield  worst-case statistical error bound of $\pm0.1$\% at 99\% confidence. For the full cluster, this leads to more than 1.66 million faults injected.
%For each full-cluster campaign, more than 1.66 million randomly sampled single-cycle bit-flip faults are injected, yielding a worst-case statistical error bound of $\pm0.1$ percentage points at 99\% confidence.

A user-instrumented testbench compares faulty execution against a
fault-free reference at micro-architecturally observable control and data
events. A fault is classified as \textit{masked} if it causes no observable
deviation or protection event, as \textit{observed corrected (OC)} if it is
detected and corrected locally, and as \textit{observed uncorrectable (OU)} if
it is detected but requires recovery. \textit{System failures (FS)} denote
abnormal control flow or loss of forward progress, while \textit{faulty data (FD)} denotes undetected corruption of architecturally observable data. 

\subsection{TCDM-Interconnect Protection}

\begin{table}[t]
\centering
\caption{TCDM-interconnect SEU fault-injection results.}
\label{tab:tcdm_flop_fi}

\begin{threeparttable}
\footnotesize
\setlength{\tabcolsep}{3pt}

\begin{tabular}{@{}lccccc@{}}
\toprule
\textbf{Design} &
\textbf{Masked} &
\textbf{OC} &
\textbf{OU} &
\textbf{FS} &
\textbf{FD} \\
& [\%] & [\%] & [\%] & [\%] & [\%] \\
\midrule

Spatz\_BL & 93.75 & --   & --   & 0.02 & 6.23 \\
Spatz\_CW & 93.61 & 6.33 & 0.00 & 0.00 & 0.06 \\
relSpatz  & 99.62 & 0.38 & 0.00 & 0.00 & 0.00 \\

\bottomrule
\end{tabular}

\end{threeparttable}
\end{table}

We evaluate the VRF--VLSU--TCDM memory-access path using a dedicated
SEU fault-injection campaign. To continuously stress the interconnect,
we use a memory-intensive workload consisting of vector loads and stores
with no intervening computation, repeatedly exercising all banks of the
TCDM crossbar. Random single-cycle bit flips are injected into the
flip-flops along the interconnect path, and in the memory cells of VRF and TCDM
endpoints. Results are in Tab.~\ref{tab:tcdm_flop_fi}. 

Both protected designs substantially reduce data corruption compared
with Spatz\_BL, owing to the ECC-protected VRF and TCDM and the redundant
transaction-control mechanisms. No FS is observed for either Spatz\_CW
or relSpatz in this campaign. Spatz\_CW exhibits a higher OC rate of 6.33\% and retains a residual FD rate of 0.06\%. For relSpatz, no FS or FD outcomes are observed in this campaign, while the OC rate is only 0.38\%. 
This difference is consistent with the component-wise protection topology of Spatz\_CW, where data and control signals crossing between independently protected modules are not continuously covered by protection. relSpatz instead maintains continuous protection across the end-to-end memory-access path, eliminating these unprotected intermediate boundaries.

\subsection{FPU Checker Effectiveness}
\label{subsec:results_fpu_checker}

\begin{figure}[t]
\centering
\includegraphics[width=0.95\columnwidth]{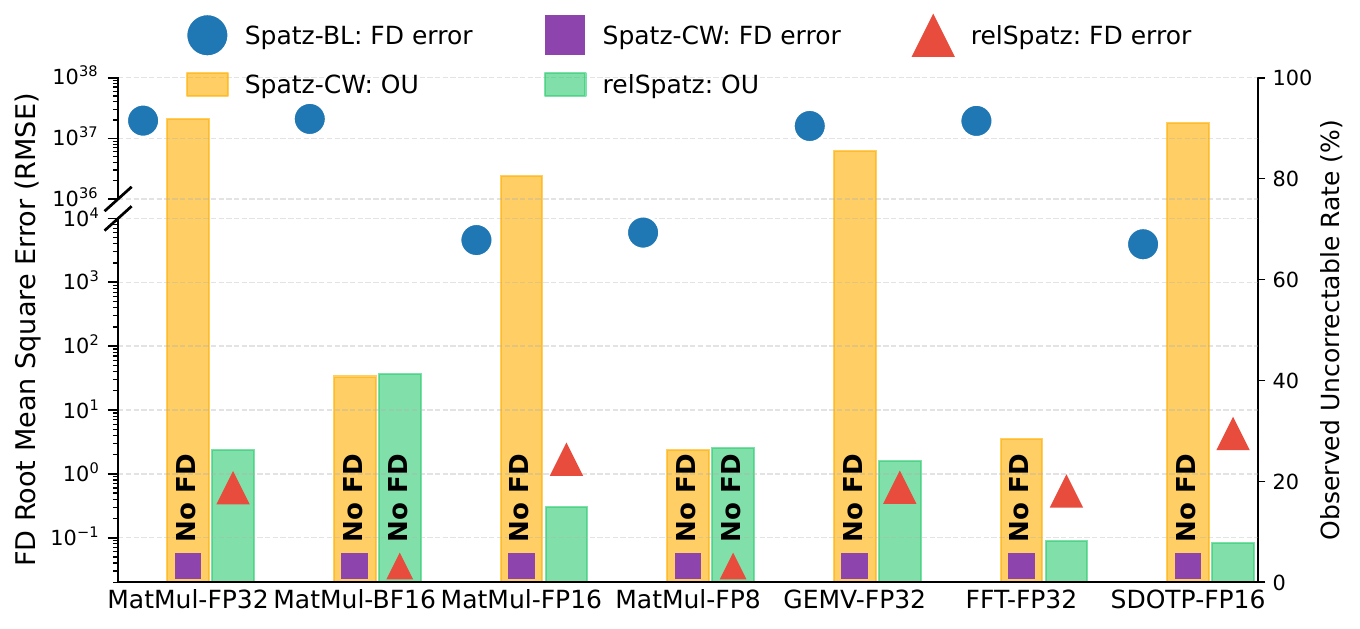}
\caption{Recovery rate and numerical severity of residual FD errors. 
%Bars report the observed-uncorrectable (OU) rate of Spatz\_CW and relSpatz.
%Markers report the RMSE of escaped faulty-data (FD)
%cases for Spatz\_BL, Spatz\_CW, and relSpatz.
``No FD'' indicates that no FD cases were observed (either masked or detected to trigger recovery).}
\label{fig:fpu_fd_ou}
\vspace{-1.6em}
\end{figure}

To evaluate the reduced-precision FPU shadow checker, we perform a SEU-fault injection campaign on the FPU input-operands and its internal registers. We evaluate GEMM/GEMV/FFT/SDOTP workloads spanning FP32, FP16, BF16, and FP8, using random inputs across the full format dynamic range. Fault outcomes follow the classification defined in Section~\ref{subsec:fault_injection}. No false positives are observed in fault-free executions.

% A detected main--shadow mismatch on an output value is classified as OU and sends fault event to the monitor, triggering recovery. Undetected faults are classified as FD. Fault-free workloads are used to check for spurious recovery activations. However, no false-positive were observed across all the campaign, for all the evaluated designs, on all workloads. 

%FPU protection is evaluated by injecting single-cycle bit flips into the FPU input-operand registers. In addition to the FP32, FP16, and FP8 configurations, we evaluate also FP16ALT execution to characterize the reuse of the FP16ALT shadow datapath as a same-precision checker. 
%
%A detected main--shadow mismatch is classified as OU and invokes recovery, whereas an undetected fault that corrupts the final workload output is classified as FD. The same fault-free workloads are also used to evaluate whether reduced-precision comparison itself causes spurious recovery activations. No false-positive checker activations were observed across the tested fault-free workloads.

\begin{figure}[t]
\centering
\includegraphics[width=0.95\columnwidth]{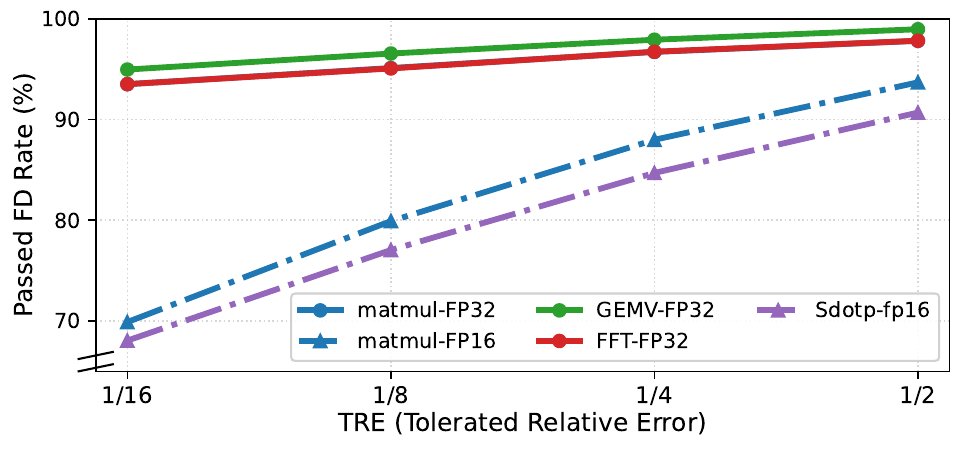}
\caption{Tolerated Relative Error of the Tested Kernels. FP8 and BF16 kernels are excluded, since they are handled with bit-exact shadowing and comparison, therefore generating no tolerated FD errors (all errors detected).}
\label{fig:TRE}
\end{figure}

Fig.~\ref{fig:fpu_fd_ou} compares the OU rate and the numerical severity of residual FD tolerated by the checker. Exact duplication in Spatz\_CW produces no FD cases but generates OU rates of 26.24--91.90\%. In contrast, relSpatz reduces the OU rate to 7.80--41.20\% by allowing small numerical deviations to be tolerated rather than triggering software recovery. Its residual FD exhibits workload-dependent Root Mean Square Error (RMSE), ranging from $5.35\times10^{-1}$ for FFT-FP32 to $4.30\times10^{0}$ for SDOTP-FP16, where both multiplication and
accumulation are shadowed at reduced precision. For BF16 and FP8, bit-exact shadowing and comparison introduce no tolerated numerical deviation, and no residual FD is observed.
As prior reduced-precision and AI reliability studies have shown that small perturbations in low-significance floating-point information can often be tolerated or masked at the application level, we further characterize the residual FD according to the significance of their numerical deviation. We use the concept of Tolerated Relative Error (TRE), introduced in \cite{santos2019reliability}.  $TRE = |Y_F^{(i)}-Y_G^{(i)}|/|Y_G^{(i)}|$, where $Y_F^{(i)}$ and $Y_G^{(i)}$ denote the faulty and golden outputs, respectively. TRE is evaluated for each residual FD tolerated by the checker without triggering recovery, quantifying its relative numerical deviation from the corresponding golden output.
% TRE of 50\%, 25\%, 12.5\%, and 6.25\% provide progressively
% finer relative-error scales associated with lower-significance
% fraction-bit perturbations. 
TRE of \(1/2\), \(1/4\), \(1/8\), and \(1/16\) represent
progressively finer relative-error scales associated with
lower-significance fraction-bit perturbations.
As shown in Fig.~\ref{fig:TRE}, approximately 97\% of FP32 residual FDs exhibit TRE \(\le 1/2\), i.e., an error below the first mantissa bit, while MatMul-FP16 and SDOTP-FP16 reach 93.68\% and 90.68\%, respectively. These results indicate that most tolerated faults are confined to relatively small numerical deviations, with only a small high-TRE tail consistent with cancellation-risk cases handled by the input-derived exponent bound. No FD was observed for FP8 or BF16 in the evaluated campaigns, due to bit-exact shadowing and comparison.

% Although this work targets the micro-architecture, and the characterization of task-level accuracy on end-to-end AI models is left to future work, the results show a viable direction for low-cost workload-driven protection against radiation-induced FD in space AI processors. To further reduce the rate of larger deviation due to cancellation, temporal-redundancy by re-executing single pathological operations and performing bit-exact checking in the main FPU is a cost-effective solution, which would introduce limited performance overhead since the operation re-try would be confined to only these cases, which are not frequent. 
Task-level accuracy on end-to-end AI models is left to future work.
Rare high-deviation cases caused by cancellation could be further
mitigated through selective bit-exact re-execution.

% \begin{figure}[t]
% \centering
% \includegraphics[width=0.85\columnwidth]{fpu_fd_error_vs_ou.pdf}
% \caption{Recovery activity and numerical severity of residual FPU faults across the
% evaluated workloads.
% Bars report the observed-uncorrectable (OU) rate of Spatz\_CW and relSpatz.
% Markers report the normalized Frobenius error of escaped faulty-data (FD)
% cases for Spatz\_BL, Spatz\_CW, and relSpatz.
% ``No FD'' indicates that no FD cases were observed and the corresponding
% numerical error is therefore undefined.}
% \label{fig:fpu_fd_ou}
% \end{figure}

\subsection{Cluster-Level Resilience and Recovery}

\begin{figure}[t]
    \centering
    \includegraphics[width=\columnwidth]{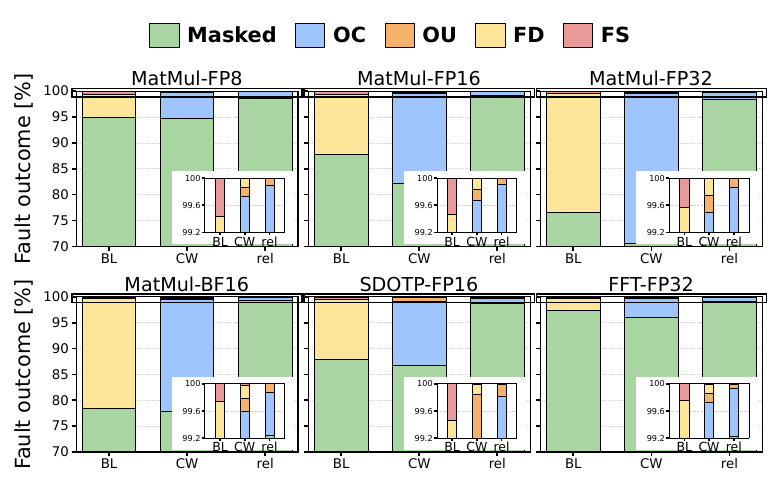}
    \caption{Cluster-Level SEU fault injection results.}
    \label{fig:Fault_injection_results}
\end{figure}

Fig.~\ref{fig:Fault_injection_results} summarizes the full-cluster fault campaigns. 
Spatz\_BL exhibits an average FS rate of 0.37\%, together with 10.62\% FD, corresponding to a dangerous-outcome rate of 10.99\%. Spatz\_CW reduces these rates to 0.01\% and 0.14\%, respectively, yielding a dangerous-outcome rate of 0.15\%. For these two configurations, all FD outcomes are considered dangerous, since neither configuration intentionally accepts output deviations as part
of its fault-management policy.
For relSpatz, the residual FD outcomes are further characterized according
to the TRE-based output-level tolerance criterion introduced in
Section~\ref{subsec:results_fpu_checker}, reflecting the precision retained by the reduced-precision shadow checker. FD with TRE \(\le 1/16\) for FP32 and TRE \(\le 1/2\) for FP16
is considered numerically tolerated, using format-dependent thresholds aligned with the reduced-precision checking granularity; larger deviations are considered dangerous. FP8 and BF16 are checked bit-exactly and therefore admit no numerical tolerance.
relSpatz achieves the same 0.01\% FS rate, with a residual FD rate of 0.13\%, with all FD outcomes satisfying the adopted numerical-tolerance criterion. Thus, no dangerous FD is observed in the full-cluster campaigns, resulting in a dangerous-outcome rate of 0.01\%.
Although the bit-exact FPU duplication in Spatz\_CW eliminates FD in the
targeted FPU campaigns, residual FD remains at the full-cluster level,
showing that other components and protection boundaries can still contribute to data corruption. The targeted interconnect campaign provides one concrete example: interfaces between independently protected regions are not continuously covered. relSpatz addresses this interface-level vulnerability through end-to-end protection. 
% Overall, relSpatz reduces dangerous outcomes by 99.9\% relative to Spatz\_BL.
% These results show that continuous end-to-end coverage can be equally important at the cluster level, consistent with the residual FD observed at unprotected boundaries in the targeted interconnect campaign. 

% Finally, recovery latency is measured in clock cycles from RTL simulations, by forcing an uncorrectable event and measuring execution from fault detection to software-visible restart. The recovery handler reaches the software restart point within 337 cycles and re-enters kernel's \texttt{main} within 366 cycles.

Detected uncorrectable (OU) events trigger interrupt-driven software recovery through the centralized fault monitor. Following fault detection, the recovery handler reaches the software restart point within 337 cycles and re-enters the kernel's \texttt{main} function within 366 cycles.

% To summarize our results, we define the Pareto frontier, shown in Fig.~\ref{fig:pareto_curves}, as the set of designs for which no alternative configuration with lower area and higher energy efficiency provides equal or higher fault tolerance across all fault scenarios. Fault tolerance is represented by $100\%-FS$ and $100\%-FD$ for system failures and data corruption, respectively. With the small-deviation tolerance enabled by reduced-precision checking, Spatz\_CW is dominated by relSpatz.
Overall, under the adopted numerical-tolerance criterion, relSpatz dominates Spatz\_CW with 16.1\% lower area, up to 44.4\% higher energy efficiency, and improved fault tolerance.

% \begin{figure}[t]
%     \centering
%     \includegraphics[width=\columnwidth]{pareto_curves_final.pdf}
%     \caption{Pareto-curves of Reliable Spatz Designs.}
%     \label{fig:pareto_curves}
%     % \vspace{-1.6em}
% \end{figure}
% ─────────────────────────────────────────────────────────────────────────────
\section{Conclusion}
\label{sec:conclusion}
% We presented relSpatz, a low-cost end-to-end fault-tolerant RISC-V vector cluster for space AI that combines end-to-end protection of the vector memory-access path, reduced-precision FPU shadow checking, TMR-protected scalar control, and parity- and redundancy-protected instruction caches with interrupt-driven recovery. Fault-injection and post-layout results show that relSpatz reduces dangerous fault outcomes by 99.9\% over the unprotected baseline while occupying 1.3× of the baseline area. Compared with conventional component-wise protection, relSpatz reduces cluster area by 16.1\% and workload power by up to 37.2\%.
% %, while its reduced-precision FPU checker reduces FPU protection area by 64\%. Recovery re-enters main within 366 cycles, demonstrating a favorable reliability–area–power trade-off for vector processing in radiation-exposed environments.
% The future work will evaluate relSpatz on complete AI models to
% quantify the impact on the task-level accuracy and robustness, and characterize it under multi-bit upset conditions.

We presented relSpatz, a low-cost end-to-end fault-tolerant RISC-V vector cluster that combines end-to-end protection of the vector memory-access path with reduced-precision FPU shadow checking. relSpatz reduces dangerous fault outcomes by 99.9\% over the unprotected baseline, with only 33.3\% area overhead, while reducing area
by 16.1\% and power consumption by up to 31.5\% versus Spatz\_CW
on the evaluated AI workloads. Future work will evaluate relSpatz on complete AI models to quantify task-level accuracy and robustness. %, and extend the analysis to multi-bit upsets.

\section*{Acknowledgment}
This work was carried out under a programme of, and funded by, the European Space Agency (ESA), under Cooperative Agreement No. 4000150094/2025/NL/GLC. The views expressed herein can in no way be taken to reflect the official opinion of ESA.

% ─────────────────────────────────────────────────────────────────────────────
\clearpage
\bibliographystyle{IEEEtran}
\bibliography{reference}

@inproceedings{cai2026not,
  author    = {Cai, M. and Kiamarzi, A. and Rossi, D. and Garofalo, A.},
  title     = {Not All Faults Are Equal: Transient-Fault Sensitivity Characterization of an Open-Source {RISC-V} Vector Cluster},
  booktitle = {Proceedings of the 23rd ACM International Conference on Computing Frontiers: Workshops and Special Sessions},
  pages     = {125--128},
  year      = {2026}
}

@inproceedings{imianosky2023implementation,
  author    = {Imianosky, Carolina and Santos, Douglas A. and Melo, Douglas R. and VieE, Felipe and Dilillo, Luigi},
  title     = {Implementation and Reliability Evaluation of a {RISC-V} Vector Extension Unit},
  booktitle = {Proceedings of the IEEE International Symposium on Defect and Fault Tolerance in VLSI and Nanotechnology Systems (DFT)},
  pages     = {1--6},
  year      = {2023}
}

@inproceedings{abich2025assessing,
  author    = {Abich, Geancarlo},
  title     = {Assessing Soft Error Reliability in Vectorized Kernels: Vulnerability and Performance Trade-Offs on {Arm} and {RISC-V} {ISAs}},
  booktitle = {Proceedings of the Design, Automation \& Test in Europe Conference (DATE)},
  pages     = {1--2},
  year      = {2025}
}

@inproceedings{imianosky2026reliability,
  author    = {Imianosky, Carolina and Santos, Douglas A. and Grignani, Wesley and Dilillo, Luigi},
  title     = {Reliability Evaluation of Vector-Accelerated Neural Network Inference on a Fault-Tolerant {RISC-V} {SoC} for Space Applications},
  booktitle = {Proceedings of the IEEE VLSI Test Symposium (VTS)},
  pages     = {1--5},
  year      = {2026}
}

@inproceedings{abed2026algorithm,
  author    = {Abed, Sergiu-Mohamed and Bagbaba, Ahmet Cagri and O'Shea, Connie and Condia, Josie E. Rodriguez and Reorda, Matteo Sonza},
  title     = {Algorithm-Based Fault Tolerance for {RISC-V} Vector Processors in Safety-Critical {AI} Applications},
  booktitle = {Proceedings of the IEEE International Symposium on On-Line Testing and Robust System Design (IOLTS)},
  pages     = {1--7},
  year      = {2026}
}

@article{barbirotta2023fault,
  author  = {Barbirotta, Marcello and Cheikh, Abdallah and Mastrandrea, Antonio and Menichelli, Francesco and Angioli, Marco and Jamili, Saeid and Olivieri, Mauro},
  title   = {Fault-Tolerant Hardware Acceleration for High-Performance Edge-Computing Nodes},
  journal = {Electronics},
  volume  = {12},
  number  = {17},
  pages   = {3574},
  year    = {2023}
}

@article{barbirotta2024enhancing,
  author  = {Barbirotta, Marcello and Minervini, Francesco and Morales, Carlos Rojas and Cristal, Adrian and Unsal, Osman and Olivieri, Mauro},
  title   = {Enhancing Fault Tolerance in High-Performance Computing: A Real Hardware Case Study on a {RISC-V} Vector Processing Unit},
  journal = {IEEE Open Journal of the Computer Society},
  volume  = {5},
  pages   = {553--565},
  year    = {2024}
}

@inproceedings{rogenmoser2026checks,
  author    = {Rogenmoser, Michael and Sauter, Philippe and Wu, Chen and Garofalo, Angelo and Benini, Luca},
  title     = {Who Checks the Checker? Enhancing Component-Level Architectural {SEU} Fault Tolerance for End-to-End {SoC} Protection},
  booktitle = {Proceedings of the IEEE VLSI Test Symposium (VTS)},
  pages     = {1--7},
  year      = {2026}
}

@article{perotti2025spatz,
  title={Spatz: Clustering compact RISC-V-based vector units to maximize computing efficiency},
  author={Perotti, Matteo and Riedel, Samuel and Cavalcante, Matheus and Benini, Luca},
  journal={IEEE Transactions on Computer-Aided Design of Integrated Circuits and Systems},
  volume={44},
  number={7},
  pages={2488--2502},
  year={2025},
  publisher={IEEE}
}

@article{dodd2003basic,
  author  = {Dodd, Paul E. and Massengill, Lloyd W.},
  title   = {Basic Mechanisms and Modeling of Single-Event Upset in Digital Microelectronics},
  journal = {IEEE Transactions on Nuclear Science},
  volume  = {50},
  number  = {3},
  pages   = {583--602},
  year    = {2003}
}

@misc{mubarik2026bit,
  author       = {Mubarik, Muhammad Husnain and Kumar, Karthik Mohan and Pena, Pedro Antonio and Varadarajan, Keshavan and Tyagi, Kunal},
  title        = {From Bit-Position Sensitivity to Unequal Error Protection for {DNN} Inference Memory},
  year         = {2026},
  eprint       = {2607.19623},
  archivePrefix = {arXiv},
  primaryClass = {cs}
}

@inproceedings{wang2018training,
  author    = {Wang, Naigang and Choi, Jungwook and Brand, Daniel and Chen, Chia-Yu and Gopalakrishnan, Kailash},
  title     = {Training Deep Neural Networks with 8-Bit Floating Point Numbers},
  booktitle = {Advances in Neural Information Processing Systems},
  volume    = {31},
  year      = {2018}
}

@inproceedings{burgess2019bfloat16,
  author    = {Burgess, Neil and Milanovic, Jelena and Stephens, Nigel and Monachopoulos, Konstantinos and Mansell, David},
  title     = {{Bfloat16} Processing for Neural Networks},
  booktitle = {Proceedings of the IEEE Symposium on Computer Arithmetic (ARITH)},
  pages     = {88--91},
  year      = {2019}
}

@article{dos2021reduced,
  author  = {dos Santos, Fernando F. and Brandalero, Marcelo and Sullivan, Michael B. and Basso, Pedro M. and H{\"u}bner, Michael and Carro, Luigi and Rech, Paolo},
  title   = {Reduced Precision {DWC}: An Efficient Hardening Strategy for Mixed-Precision Architectures},
  journal = {IEEE Transactions on Computers},
  volume  = {71},
  number  = {3},
  pages   = {573--586},
  year    = {2021}
}

@article{coelho2025impact,
  author  = {Coelho, Bruno Loureiro and dos Santos, Fernando Fernandes and Saveriano, Matteo and Allen, Gregory and Daniel, Andrew and Guertin, Steven and Vartanian, Sergeh and Wyrwas, Edward and Frost, Christopher and Rech, Paolo},
  title   = {Impact of Radiation-Induced Effects on Embedded {GPUs} Executing Large Machine Learning Models},
  journal = {IEEE Transactions on Nuclear Science},
  volume  = {72},
  number  = {8},
  pages   = {2652--2661},
  year    = {2025}
}

@misc{zhang2015reduced,
  author       = {Zhang, Yaqi and Nathan, Ralph and Sorin, Daniel J.},
  title        = {Reduced Precision Checking to Detect Errors in Floating Point Arithmetic},
  year         = {2015},
  eprint       = {1510.01145},
  archivePrefix = {arXiv},
  primaryClass = {cs}
}

@inproceedings{santos2019reliability,
  author    = {Santos, F. and Lunardi, Caio and Oliveira, Daniel and Libano, Fabiano and Rech, Paolo},
  title     = {Reliability Evaluation of Mixed-Precision Architectures},
  booktitle = {Proceedings of the IEEE International Symposium on High Performance Computer Architecture (HPCA)},
  pages     = {238--249},
  year      = {2019}
}

@article{rebelo2025applications,
  title={Applications of ai in space domain},
  author={Rebelo, Luciana and Basciani, Francesco and Pelliccione, Patrizio},
  journal={ACM Computing Surveys},
  volume={58},
  number={1},
  pages={1--38},
  year={2025},
  publisher={ACM New York, NY}
}

@inproceedings{bonet2022sparrow,
  title={SPARROW: A low-cost hardware/software co-designed SIMD microarchitecture for AI operations in space processors},
  author={Bonet, Marc Sol{\'e} and Kosmidis, Leonidas},
  booktitle={2022 Design, Automation \& Test in Europe Conference \& Exhibition (DATE)},
  pages={1139--1142},
  year={2022},
  organization={IEEE}
}
\end{document}